\documentclass[11pt,a4paper]{article}

\usepackage[T1]{fontenc}
\usepackage[utf8]{inputenc}
\usepackage{lmodern}
\usepackage[margin=25mm]{geometry}
\usepackage{microtype}
\usepackage{amsmath,amssymb}
\usepackage{graphicx}
\usepackage{float}
\usepackage{booktabs,makecell,tabularx,array}
\usepackage{verbatim}
\usepackage{xcolor}
\usepackage{newunicodechar}
\newunicodechar{。}{.}
\usepackage[numbers,sort&compress]{natbib}
\usepackage[font=small,labelfont=bf]{caption}
\usepackage[hidelinks]{hyperref}

\numberwithin{equation}{section}

\title{Privileged latent representations for sparse-sensing control in high-dimensional physical systems}
\author{%
Junjie (Jacky) Zhang\textsuperscript{1,*},
Jacob Page\textsuperscript{2},
and Georgios Rigas\textsuperscript{1}\\[0.5em]
\small\textsuperscript{1}Department of Aeronautics, Imperial College London\\
\small\textsuperscript{2}School of Mathematics and Maxwell Institute for Mathematical Sciences, University of Edinburgh\\[0.5em]
\small\textsuperscript{*}Corresponding author(s). E-mail(s): 
\href{jacky.zhang20@imperial.ac.uk}{\texttt{jacky.zhang20@imperial.ac.uk}}
}
\date{}

\begin{document}
\maketitle

\begin{abstract}
Numerical simulations provide rich descriptions of spatio-temporal dynamics of complex physical dynamics, yet deployed controllers in practical engineering applications must often operate with only a handful of sensors. Bridging this gap requires identifying the information essential for control and learning to infer it from limited measurements. We introduce \emph{PLatent}, a framework that combines full-state information and sparse sensor measurements during training to discover state-of-the-art controllers that operate using sparse measurements alone at deployment. This is achieved by discovering a low-dimensional embedding that best captures predictive and control-relevant dynamics. This is jointly-embedded from the sparse measurements, enabling the policy to make optimal decision from the low-dimensional space.
We apply PLatent to discover dynamic flow control strategies in chaotic and non-chaotic two- and three-dimensional wake flows. Using just 4 to 16 surface sensors as sparse measurements, PLatent recovers 98.1\% of the drag reduction achieved by controllers with access to full measurements from 200 to 2,416 sensors at deployment. We also demonstrate its applications on a suite of twelve partially observed locomotion tasks. These results provide a pathway from information-rich simulations to sensor-limited control of complex spatio-temporal systems.

\end{abstract}

\section{Introduction}
Controlling complex physical systems requires identifying effective control strategies from high-dimensional and nonlinear dynamics. Although access to the full system state can facilitate this process, such information is rarely available in practical settings, where controllers must instead rely on limited sensor measurements. In optimizing aerodynamic performance of a vehicle, for example, pressure sensors can be mounted on the surface of the vehicle, while evolving wake structures are difficult to measure during operation~\cite{choi2014aerodynamics, chen2024sparse}. Similar instantaneous readings may therefore correspond to distinct hidden flow configurations with different responses to actuation. Observation histories can help resolve this ambiguity~\cite{xia2024active}, yet learning effective control policies directly from sparse observations remains challenging, particularly as the underlying dynamics become more complex or the available sensing becomes increasingly limited.

Reinforcement learning (RL) learns feedback policies through interaction with
a dynamical system~\cite{sutton1998reinforcement}. Its potential for flow control
has been demonstrated numerically~\cite{zolman2025sindy, suarez2025flow, suarez2023active, pivot2017continuous,tang2020robust,paris2021robust,guastoni2023deep,chen2023deep,font2025deep,wang2024learn,wang2024dynamic,sonoda2023reinforcement,li2022reinforcement, ren2021applying,rabault2019artificial,verma2018efficient}
and experimentally~\cite{renn2022machine,shimomura2020closed,zong2025closed,fan2020reinforcement,kong2026deep, zhang2026real}.
Studies using partial measurements, dynamic sensor features and observation
histories address the constraints of sparse flow
sensing~\cite{xia2024active,wang2024dynamic,beckers2024deep}.
These results demonstrate the value of temporal information when instantaneous
measurements provide an incomplete description of the flow.
More generally, recurrent policies and latent state models compress past
observations and actions for decision
making~\cite{hausknecht2015deep,ni2021recurrent,hafner2023mastering}.
The resulting representation must retain information useful for predicting
control outcomes, which can be difficult to learn from sparse measurements
and rewards alone.

This challenge connects RL to state estimation and reduced-order modelling,
which infer flow states and dynamics from limited
measurements~\cite{adrian1988stochastic,willcox2006unsteady,
loiseau2018sparse}.
Learned sensor-to-state maps extend these approaches to nonlinear
reconstruction from sparse sensors or wall
measurements~\cite{erichson2020shallow,fukami2021global,
guastoni2021convolutional}, while temporal models exploit measurement
histories to recover information unavailable from instantaneous
observations~\cite{bakarji2023discovering,tomasetto2025reduced}.
Complementary work learns compact representations of flow evolution and
physically relevant observables~\cite{maulik2021reduced,
fukami2023manifold}, with control-oriented estimation and predictive
control connecting state inference to
actuation~\cite{li2022machine,marra2024self,marra2025latent}.
Building on these advances, we seek representations that retain only the
information needed to predict control outcomes, without requiring
full-field reconstruction. We use privileged supervision to learn these
representations from sparse observation histories, training them jointly
for policy learning and action-conditioned prediction.

Richer observations are often available during simulation or instrumented training than at deployment. This asymmetry has been exploited through asymmetric actor--critic learning~\cite{pinto2018asymmetric,baisero2022unbiased} and teacher--student policy transfer~\cite{chen2020learning}. Rapid Motor Adaptation trains a history-based module to infer a privileged embedding of environmental properties used by a control policy~\cite{kumar2021rma}. The informed-POMDP (partially observable Markov decision process) framework formalises training with additional information: Informed Dreamer uses it to learn a predictive and reconstruction-based world model~\cite{lambrechts2023informed}. In high-dimensional spatio-temporal systems, rich observations describe many spatially distributed, interacting degrees of freedom with nonlinear and potentially chaotic evolution. Exploiting this information for control motivates learning a compact representation that retains the dynamical features relevant to rewards and the system's response to actuation.

Predictive state representations motivate encoding histories through action-conditioned future predictions~\cite{littman2001predictive}, while joint-embedding methods learn by predicting target representations~\cite{lecun2022path,assran2023self}. 
Inspired by these advances, we introduce \emph{PLatent}, a privileged context--target joint-embedding framework for partially observable control.
PLatent operates using a \emph{pair} of encoders which coupled in latent space.
A \emph{target encoder} learns a compact, control-relevant representation from rich observations through value, reward and multi-step dynamics prediction, while a \emph{context encoder} learns to embed the sparse observations. Only the context encoder is active at deployment.
For a controller equipped with only a few local sensors, similar instantaneous readings may correspond to distinct hidden spatio-temporal dynamics with different responses to actuation. To alleviate this, we use static distillation to align a projection of the current context embedding with the target embedding, and learn models to auto-regressively time march both. Alongside this predictive supervision, the policy is jointly optimised directly from the context representation throughout RL training.
Deployment requires only the context encoder and policy.

\section{Results}

PLatent learns a control-relevant low dimensional representation of high-dimensional `privileged' observations, and distils its temporal evolution into a context encoder operating on sparse observation histories. The policy is jointly optimised directly from the context representation throughout reinforcement learning. Figure~\ref{fig:framework} provides an overview of the learning framework, including its training objectives, deployed controller, and control performance under partial observability.

\subsection{Privileged training and sparse-sensing deployment}
\label{sec:framework}

\begin{figure}
    \centering
    \includegraphics[width=\linewidth]{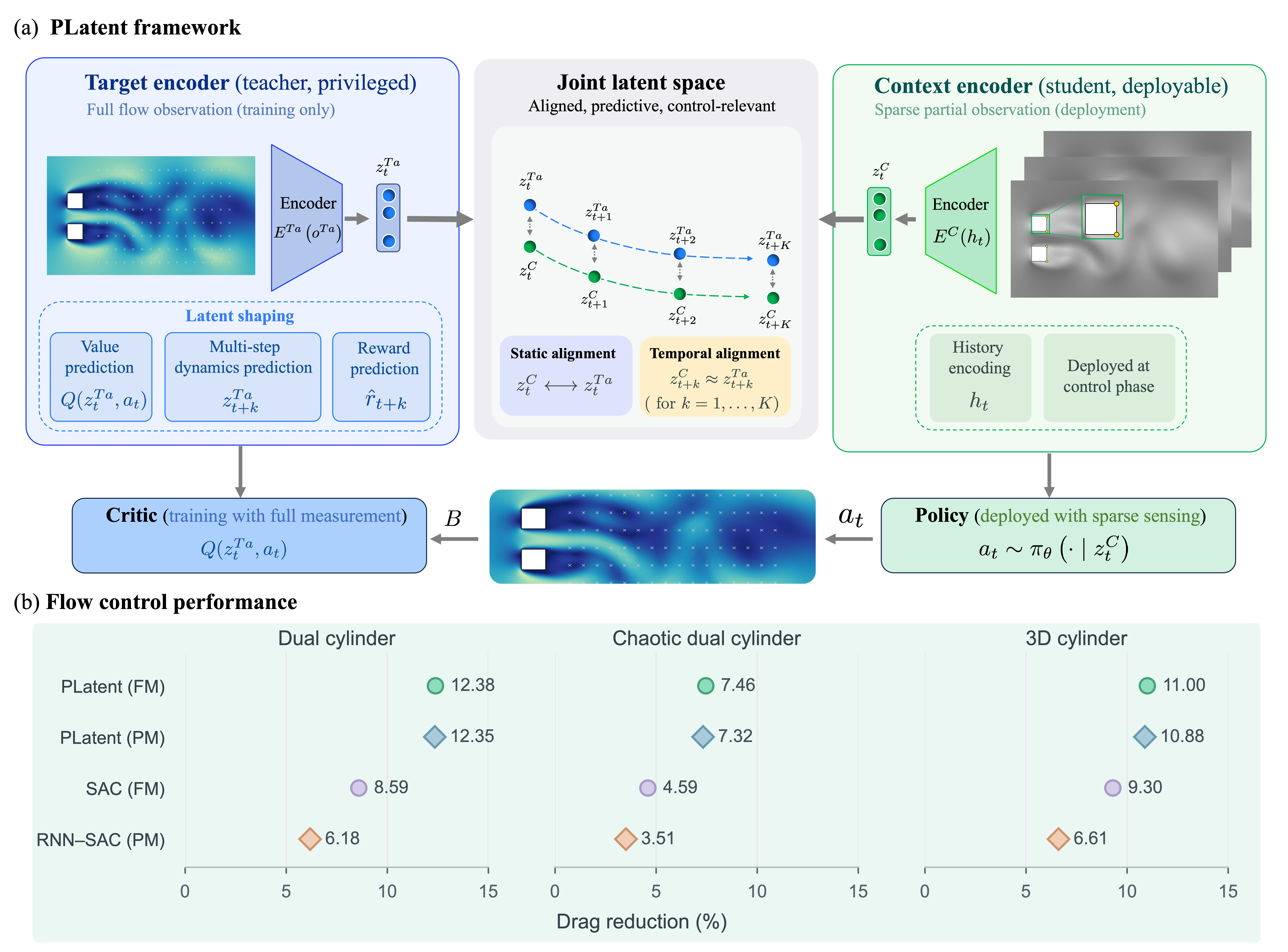}
    \caption{(a) PLatent: privileged representation learning for sparse-sensing control.
    The target encoder (blue) uses rich training observations to learn a latent
    state shaped by value, reward and multi-step dynamics prediction. The
    context encoder (green) uses a history of sparse observations and past
    actions. Static alignment matches a projection of the current context
    latent to the target latent; temporal alignment matches predictions
    initialised from the context latent to future target embeddings under the
    recorded actions. The privileged critic guides policy
    learning. Only the context encoder and policy are required at deployment. (b) Time-averaged drag reduction across three flow-control tasks, comparing with the soft actor critic backbone~\cite{haarnoja2018soft}. FM denotes full measurements (surface and wake sensors), whereas PM denotes partial measurements (surface sensors only) during policy deployment.}
    \label{fig:framework}
\end{figure}

At time $t$, the training data contain a privileged observation $o^{Ta}$,
such as dense wake sensors, alongside the sparse measurement $o^{C}_t$ available to
the controller. The target encoder produces $z_t^{Ta}=E^{Ta}(o^{Ta})$.
The context encoder produces $z_t^C=E^C(h_t)$ from a finite history $h_t$
of sparse observations($o^{C}_t$) and past actions. During both training and deployment,
the actor selects actions from the context latent:
\begin{equation}\label{eq:policy-context}
    a_t\sim\pi_\theta(\cdot\mid z_t^C).
\end{equation}
During training, privileged critics evaluate these actions using $z_t^{Ta}$. 
This asymmetric actor--critic arrangement lets rich measurements guide
learning while keeping the policy's input available at deployment. The target--context architecture is integrated into the maximum-entropy reinforcement learning framework Soft Actor--Critic (SAC)~\cite{haarnoja2018soft}. Figure~\ref{fig:framework}(b) summarises the control performance across three flow-control tasks of increasing complexity. By learning a control-relevant latent representation, PLatent consistently outperforms the SAC backbone under full observability (FM). Through privileged-to-context distillation, PLatent further achieves more than 64\% drag reduction to RNN-SAC under partial observability (PM), using only sparse surface measurements at deployment. Replayed trajectory segments train both representations and the policy.
The target encoder learns alongside the controller through via a series of objective functions, with full details provided in next section.

\subsection{Learning a control-relevant target representation}

The privileged critic shapes the target representation through its
action-value objective. Inspired by latent-MDP approaches~\cite{gelada2019deepmdp, hansen2024td},
we train a dynamics head $f_z^{Ta}$ and a reward head $f_r^{Ta}$ on
recorded action sequences. Starting from $\hat z_t^{Ta}=z_t^{Ta}$, the
heads predict the next target latent and the immediate reward at each step
$j=t,\ldots,t+K-1$,
\[
    \hat z_{j+1}^{Ta}=f_z^{Ta}(\hat z_j^{Ta},a_j),
    \qquad
    \hat r_j=f_r^{Ta}(\hat z_j^{Ta},a_j).
\]
The training targets are the embedding $E^{Ta}(i_{j+1})$ of the next
privileged observation and the recorded reward $r_j$, respectively. Methods~\ref{app:training} introduce the details for training target representations. The relevant network parameters are provided in Methods~\ref{methods:training_parameter}.

\subsection{Inferring the representations and its future evolution}
\label{sec:static}

The context encoder is trained with two complementary alignment objectives.
\emph{Static alignment} matches the present target state inferred from the
available history. A prediction head $f_p^C$ maps the context latent into
target coordinates:
\begin{equation}\label{eq:static}
\mathcal L_{\mathrm{static}}
=\big\|f_p^C(z_t^C)-\operatorname{sg}(z_t^{Ta})\big\|_2^2.
\end{equation}
Here $\operatorname{sg}$ stops gradients through the target in this loss;
the target encoder still learns from its own objectives. The projection
allows the encoders to use different coordinates, while the actor receives
the unmodified $z_t^C$.

\emph{Temporal alignment} additionally trains the context latent to support
prediction of future target states under a specified action sequence.
A separate context predictor starts from $\hat z_t^C=z_t^C$ and rolls
forward without receiving future observations:
\begin{equation}\label{eq:context-rollout}
\hat z_{t+k}^C=f_z^C(\hat z_{t+k-1}^C,a_{t+k-1}),
\qquad k=1,\ldots,K.
\end{equation}
The first prediction maps the context seed into target coordinates;
subsequent predictions remain in those coordinates. The loss supervises
every rollout step against the corresponding future target embedding:
\begin{equation}\label{eq:temporal}
\mathcal L_{\mathrm{temporal}}
=\frac{\sum_{k=1}^K\rho^{k-1}
\big\|\hat z_{t+k}^C-\operatorname{sg}(z_{t+k}^{Ta})\big\|_2^2}
{\sum_{k=1}^K\rho^{k-1}},\qquad 0<\rho\le1.
\end{equation}
The weight $\rho$ controls the emphasis on later predictions and is distinct
from the return discount $\gamma$. Gradients pass through the rollout to
the context encoder. Static alignment constrains the present representation;
temporal alignment directly constrains its predictive use over several steps.
Both losses use detached target embeddings and are combined as in
Methods~\ref{app:training}.

The two rollout models serve different purposes: the target model shapes
the privileged representation, whereas the context model transfers its
low-dimensional latent structure to sparse sensing. At deployment, action selection
requires only the context encoder and actor; neither rollout model is used
for planning.
\\

\subsection{Benchmarks across distinct physical domains}
\begin{figure}[htbp]
    \centering
    \includegraphics[width=\linewidth]{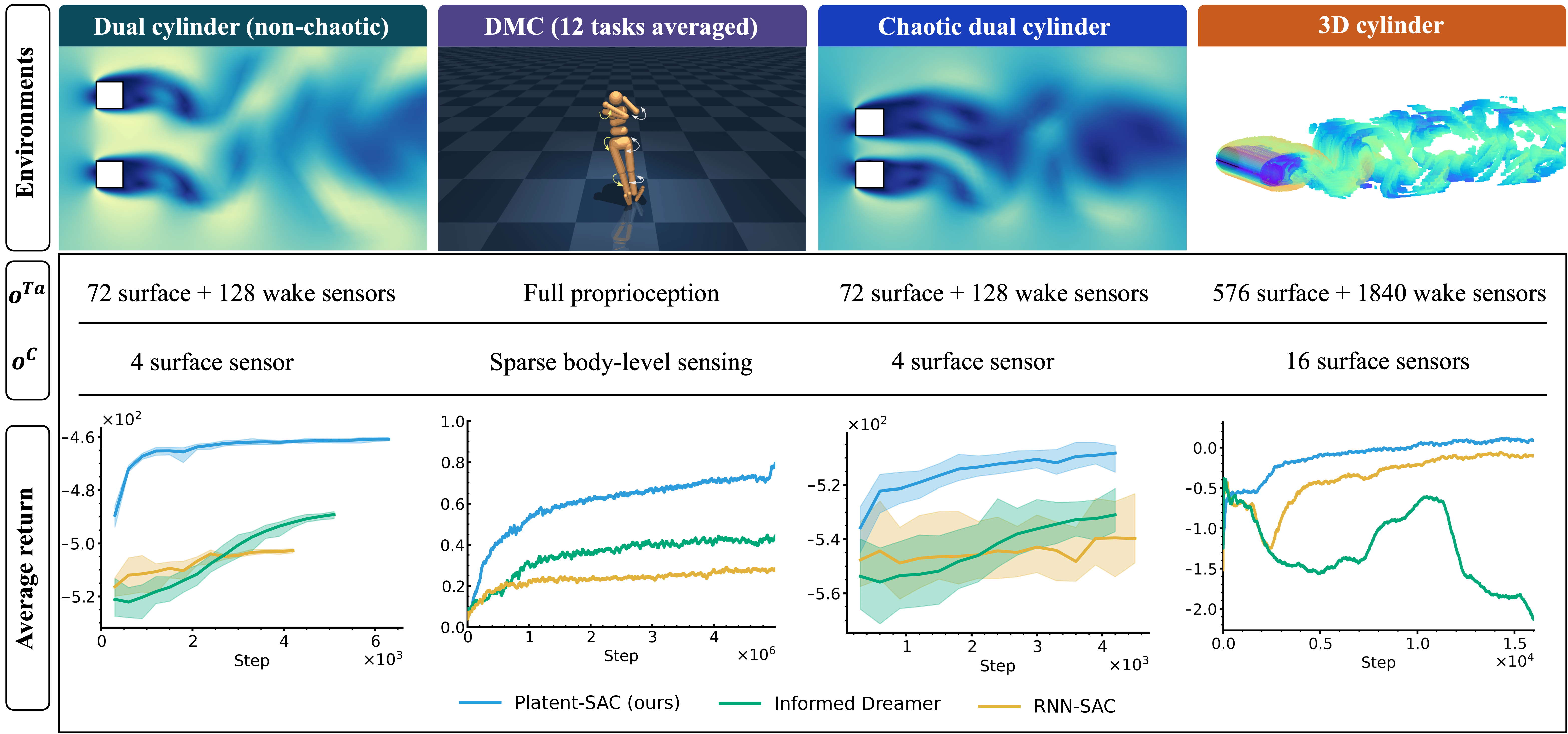}
    \caption{
    Benchmark comparison across four domains.
    The columns show four partially observed domains: non-chaotic dual-cylinder wake control, DeepMind Control Suite~\cite{tassa2018deepmind} locomotion (averaged over 12 tasks), chaotic dual-cylinder wake control, and three-dimensional cylinder wake control~\cite{becktepe2026plug}.
    The \(o^{Ta}\) row shows the privileged observations available to the target encoder during training but unavailable at deployment, whereas the \(o^C\) row shows the partial observations available to the deployable context encoder.
    For the locomotion tasks, the context encoder receives sparse body-level sensing, while the target encoder receives full proprioceptive observations (see Methods~\ref{sec:DMC}).
    For the wake-control tasks, the context encoder receives sparse surface sensors, while the target encoder receives the dense wake information. The final row compares the learning performance of the proposed framework with Informed Dreamer and RNN--SAC baselines.
    }
    \label{fig:benchmark}
\end{figure}

We evaluate the privileged joint-embedding framework across three classes of
control tasks: 12 locomotion tasks from the DeepMind Control Suite (DMC)~\cite{tassa2018deepmind} (Methods~\ref{sec:DMC}), two
dual-cylinder wake-control tasks operating in non-chaotic and chaotic regimes (Methods~\ref{methods:dual_cylinder}),
and a three-dimensional cylinder wake-control task involving fully
three-dimensional wake interactions (Methods~\ref{methods:cylinder_3d}). The range of problems considered features a variety of sources of difficulty in realistic control problems:

The locomotion tasks involve high-dimensional articulated dynamics, coupled degrees of freedom, and the coordination of multiple actuators from incomplete
observations. The non-chaotic dual-cylinder wake provides a comparatively
structured flow control setting with an underlying low-dimensional dynamical structure in which the unresolved dynamics are
dominated by coherent and approximately recurrent wake evolution. Reducing the gap between the cylinders produces a chaotic wake with greater sensitivity to the hidden flow state, making the control task more challenging under partial observability.
The three-dimensional cylinder task additionally requires the controller to infer spatially distributed wake interactions from severely under-resolved surface sensing. 
The benchmarks therefore examine the framework across distinct challenges, including high-dimensional coordination, partial observability, limited predictability, and spatially distributed dynamics.

Across all tasks, the asymmetry between training and deployment is kept consistent. During training, the target encoder receives an information-rich privileged observation ($o^{Ta}$), comprising either full proprioceptive variables or a dense representation of the flow state, whereas the context encoder receives only the sparse observation history ($h_t$). At deployment, both the target encoder and the privileged observations are removed, and the policy acts exclusively from the context representation ($E^C(h_t$)). All methods are therefore evaluated under identical deployment-time sensing constraints.

We compare the proposed framework against two complementary baselines. The first is recurrent SAC (RNN--SAC)~\cite{ni2021recurrent}, a strong model-free baseline for partially observable Markov Decision Processes (POMDPs) in which both the actor and critic use gated recurrent units (GRUs) to compress the observation--action history into a recurrent state. This represents the widely-used approach of addressing partial observability through recurrent memory alone, without access to privileged information. The second is Informed Dreamer, which, like our method, exploits asymmetric information between training and deployment, but does so within the Dreamer V3~\cite{hafner2023mastering, lambrechts2023informed} world-model framework. Together, these baselines distinguish the benefit of privileged representation distillation from both conventional recurrent state estimation and privileged model-based latent learning.

Figure~\ref{fig:benchmark} provides a representative comparison of the resulting learning dynamics. The PLatent framework generally learns effective control policies with fewer environment interactions and achieves higher final returns than the two baselines. These improvements are observed across both high-dimensional locomotion and partially observed wake-control tasks, indicating that the benefits are not restricted to a particular physical system or source of partial observability.

\begin{figure}
    \centering
    \includegraphics[width=\linewidth]{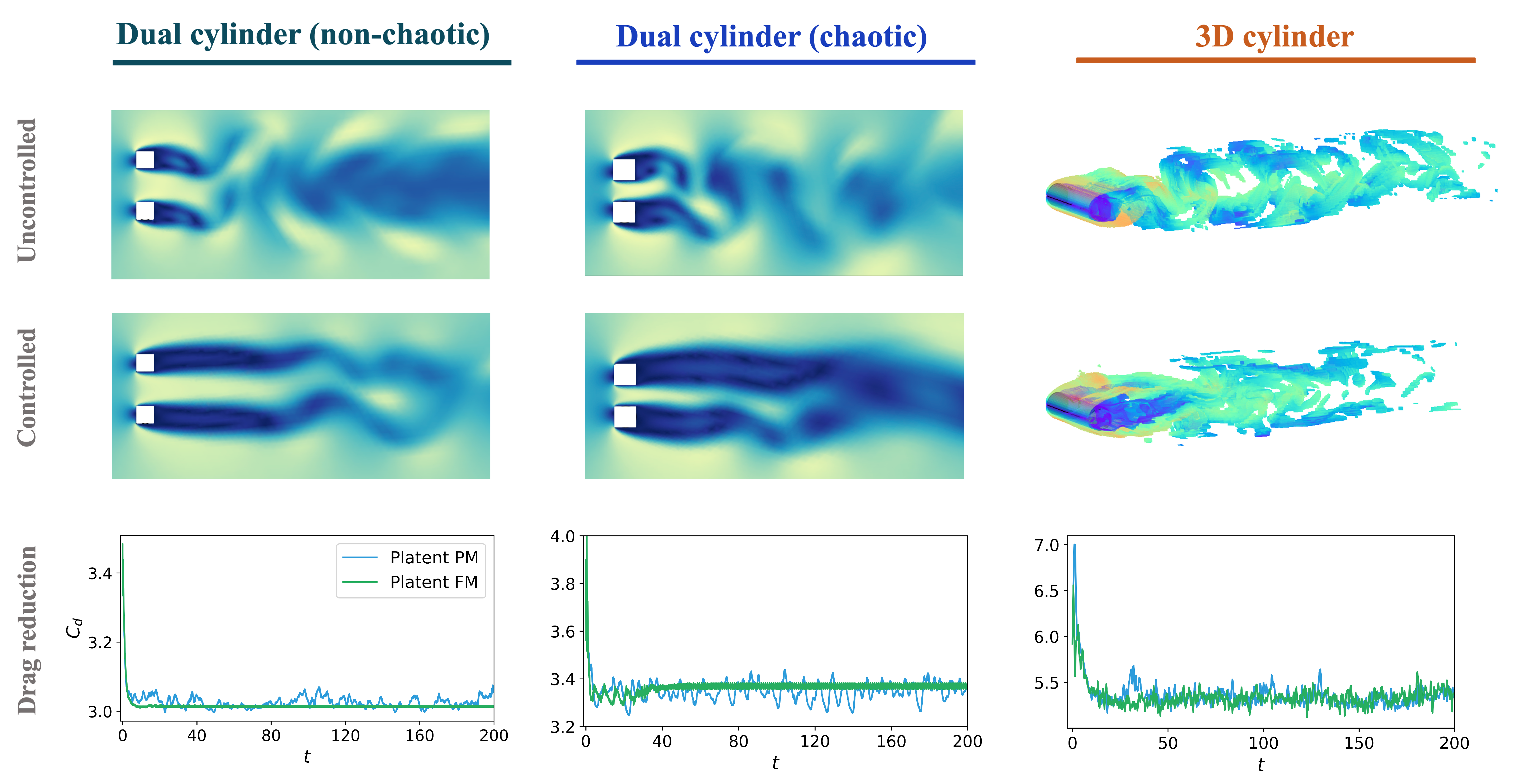}
     \caption{Uncontrolled (top row) and controlled (middle row) flow fields, along with their corresponding drag-reduction histories (bottom row), for the three flow-control problems considered in this study. Results from the FM (full-observation setting) are also included as an oracle benchmark to assess the extent to which the proposed method recovers the performance achievable with complete state information.
     } 
    \label{fig:flow-control-evaluation}
\end{figure}

To assess the closed-loop performance of PLatent in the flow-control environments, Figure~\ref{fig:flow-control-evaluation} compares representative uncontrolled and PLatent-controlled flow fields and presents the corresponding drag-coefficient histories for the non-chaotic dual-cylinder, chaotic dual-cylinder, and three-dimensional cylinder wakes. PLatent uses histories from only four surface sensors in each dual-cylinder case and 16 surface sensors in the three-dimensional case. We also include a full-measurement (FM) controller, under the same PLatent framework, which retains access to dense measurements from 200 and 2416 sensors, respectively, during both training and deployment. This controller serves as an empirical oracle benchmark for assessing how closely sparse-sensing control approaches the performance obtained with dense flow information. 
In both non-chaotic and chaotic cases, the controlled snapshots show a suppression of the vortex street which forms downstream of the obstacles, accompanied by sustained reductions in drag. PLatent closely approaches the FM drag levels in all the flow control cases. This performance recovery suggests that the learned context representation retains much of the hidden information needed for flow control.

\subsection{Interpretation of the learned latent representations}\label{sec:results-latent}

\begin{figure}[htbp]
    \centering
    \includegraphics[width=\linewidth]{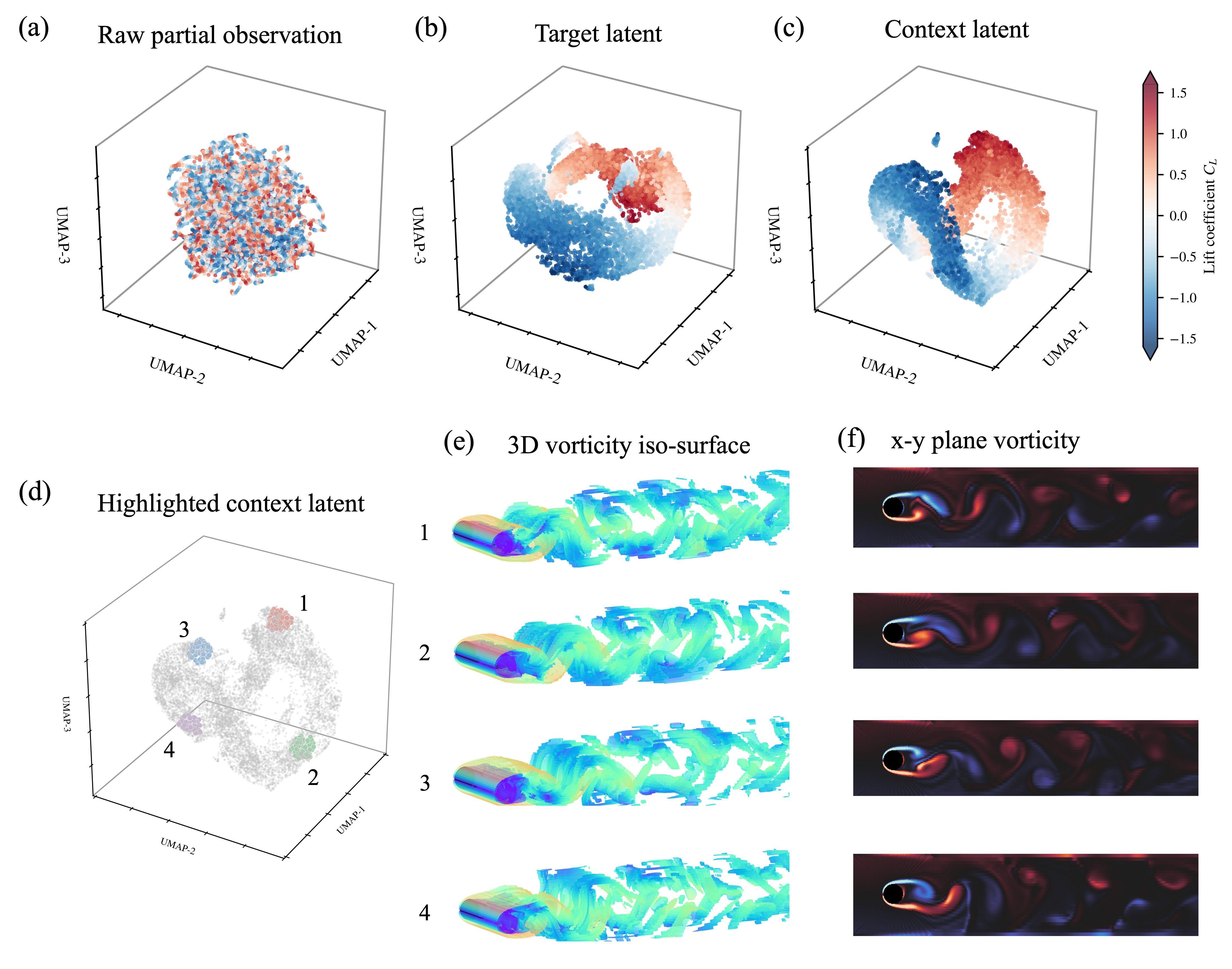}

    \caption{Physical interpretation of the learned representations for the
    uncontrolled three-dimensional cylinder wake at $Re=250$.
    (a--c) Three-dimensional UMAP embeddings of the raw partial measurement histories,
    target latent $z_t^{Ta}$, and context latent $z_t^C$, respectively,
    coloured by the instantaneous lift coefficient $C_L$.
    (d) Four selected regions of the context embedding; colours identify
    regions and do not use the lift colour scale in (a--c).
    (e,f) Associated three-dimensional vorticity isosurfaces and vorticity
    fields in an $x$--$y$ plane, respectively, with rows corresponding to
    regions 1--4. The selected fields illustrate differences in shear-layer
    roll-up, vortex position, and three-dimensional wake configuration.}
    \label{fig:umap}
\end{figure}

Given the success of the learned controllers, we examine now the latent representation in the context encoder, and attempt to connect it to dynamical events in the flow for the three-dimensional wake,

for which the controller receives histories from only 16 surface sensors. In this
transitional regime, primary vortex shedding can coexist with secondary
three-dimensional instabilities and spanwise variations in wake
structure~\cite{williamson1996three,barkley1996three}. A useful representation
must therefore extract information about the evolving wake from measurements
that do not directly resolve it.

Figure~\ref{fig:umap}(a--c) compares three-dimensional UMAP embeddings of the
raw partial measurements, the privileged target latent $z_t^{Ta}$, and the
context latent $z_t^C$, coloured by the instantaneous lift coefficient $C_L$.
The raw-input embedding forms a densely intermingled cloud, with markedly
different lift values appearing close together. In contrast, the target
embedding exhibits a curved, lift-ordered structure: positive- and
negative-lift states occupy distinct regions, with intermediate values
distributed between them. 
The context embedding exhibits a qualitatively similar structure in the UMAP visualisation despite receiving only sparse histories. This correspondence is
consistent with the transfer of physically informative features through
privileged distillation. 
Identical embedding geometries are not expected, because the latent alignment of the two representations is imposed through learned prediction heads and the two encoders may use different coordinates. 
The relevant observation is the organisation by physical state, rather than the precise shape of the UMAP projection.

To connect this low-dimensional organisation to the underlying flow, we examine four selected regions of the context embedding and their associated wake fields
(Figure~\ref{fig:umap}(d--f)). In the $x$--$y$ sections, regions 1 and 2 show
different stages of roll-up of the lower shear layer (red), from a
compact structure close to the cylinder to a larger lobe extending farther
into the wake. Regions 3 and 4 show the complementary development of the
upper-shear-layer structure (blue), together with downstream displacement
of the red lobe. These configurations are consistent with distinct
phases of alternating vortex formation and advection. Thus, the context
representation distinguishes wake configurations associated with where
vortices are forming and how far the shed structures have progressed
downstream. 

\begin{figure}
    \centering
    \includegraphics[width=\linewidth]{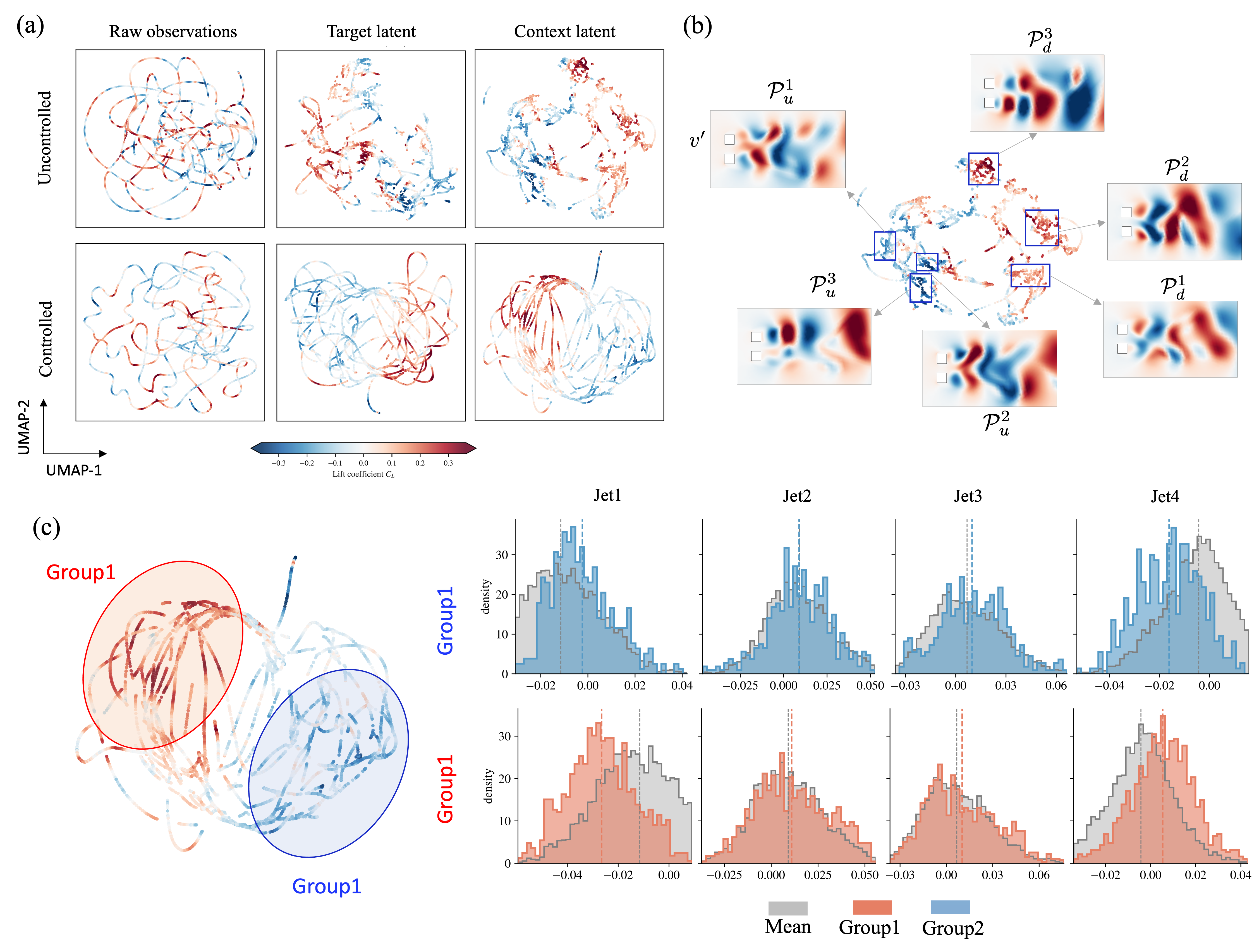}
    \caption{ Interpretation of the learned latent representations for the chaotic
    dual-cylinder wake.
    (a) UMAP projections of the raw sparse-sensor history, learned target latent
    \(z^{Ta}_t\), and context latent \(z^C_t\) for the uncontrolled baseline
    (top) and RL-controlled flow (bottom), coloured by the lift coefficient
    \(C_L\).
    (b) Corresponding \(v'\) fields associated with selected clusters in the UMAP
    projection of the uncontrolled \(z^C_t\). The clusters represent coherent wake
    configurations characterised by upward-deflected
    \(\bigl(\mathcal{P}^{1\text{--}3}_u\bigr)\) and downward-deflected
    \(\bigl(\mathcal{P}^{1\text{--}3}_d\bigr)\) perturbation structures,
    indicating that the context latent distinguishes hidden wake configurations
    from sparse surface measurements.
    (c) Distributions of the control signals for two selected groups in the UMAP projection of the controlled \(z^C_t\). The grey histogram denotes the overall action distribution, while the red and blue histograms correspond to Groups 1 and 2, respectively, defined by their lift-conditioned latent clusters.}
    \label{fig:umap_dual_cylinder}
\end{figure}

A similar pattern is observed in the chaotic dual-cylinder flow, shown in figure~\ref{fig:umap_dual_cylinder}(a). In the two-dimensional UMAP projections, raw sensor histories form tangled, self-overlapping structures in which samples associated with distinct lift states remain interspersed. This mixing is consistent with state aliasing under sparse sensing. The corresponding target and context embeddings instead form structured, lift-ordered trajectories. Compared with the uncontrolled case (top row), the controlled case (bottom row) exhibits more compact and organised latent trajectories, showing that the policy restricting the wake to a narrower, more regular region of its dynamics.

To assess whether this latent organization admits a physical interpretation,
Fig.~\ref{fig:umap_dual_cylinder}(b) examines six representative regions of the context
embedding. For each region, we select the corresponding
transverse-velocity fluctuation fields, \(v'\). The resulting fields reveal
distinct coherent wake configurations: regions
\(\mathcal{P}^{1}_u\)--\(\mathcal{P}^{3}_u\) are associated with
upward-deflected perturbation structures, whereas
\(\mathcal{P}^{1}_d\)--\(\mathcal{P}^{3}_d\) capture their approximately
antisymmetric downward-deflected counterparts. This correspondence shows that
the latent organisation reflects more than variations in \(C_L\): nearby
points in the learned context representation are associated with physically
similar hidden wake configurations inferred from sparse surface measurements.

Finally, we examine how the learned latent representation relates to the behaviour of the control policy. We partition the controlled context embedding into two groups according to their lift-conditioned latent clusters and compare the corresponding distributions of the four jet actions. As shown in Fig.~\ref{fig:umap_dual_cylinder}(c), the policy behaviour varies systematically between the two latent groups. This distinction is particularly pronounced for jets 1 and 4, corresponding to the lower jet of the lower cylinder and the upper jet of the upper cylinder, respectively, for which the two groups exhibit opposite biases relative to the overall action distribution. These results indicate that the policy responds differently to distinct regions of the learned context representation.
\\
Taken together with the latent-space organisation and the associated flow-field structures, these embedded information make intuitive sense in the context of feedback control: the consequences of actuation depend on the evolving near-wake configuration, so distinguishing stages of corresponding flow structures formation and advection can help the policy condition its response on the flow state. The two encoders play complementary roles in making this information accessible. The target encoder is trained to organise privileged observations into a compact, low-dimensional representation, emphasising control-relevant structure while reducing the influence of irrelevant variability. The context encoder, in turn, is trained through distillation to recover this control-relevant information from sparse measurement histories, helping to distinguish physically different wake configurations that may appear indistinguishable in instantaneous partial measurements.

\subsection{Predicting returns from sparse observations}
\label{sec:return certificate validation}
The preceding analysis showed that the context latent retains information relevant to decision making. We now explore the extend to which it captures the rewards that will follow a sequence of actions.

We compare three estimates of the same return on trajectories collected with
the trained deterministic context policies on all control tasks in our benchmarks. For each recorded
action sequence, the \emph{environment estimate} uses the rewards actually
received. The \emph{target estimate} predicts rewards from the target representation $z^{Ta}$ at each step. The \emph{context estimate} predicts those same
rewards from the context representation $z^C$ available at the start of the
sequence. 

For a segment starting at time $t$, each estimate sums discounted rewards
over $K$ steps and adds a terminal value for the return beyond the segment.
At $K=1$, the comparison tests the immediate reward and the value after one
action. Increasing $K$ tests how well the context latent predicts the sum of rewards
over a longer action sequence. The three estimates are
\begin{align}
G_{t,K}^{\mathrm{env}}
&=\sum_{k=0}^{K-1}\gamma^k r_{t+k}
 +\gamma^K V(z_{t+K}^{Ta};z_{t+K}^C),\label{eq:G-environment}\\
G_{t,K}^{Ta}
&=\sum_{k=0}^{K-1}\gamma^k f_r^{Ta}(z_{t+k}^{Ta},a_{t+k})
 +\gamma^K V(z_{t+K}^{Ta};z_{t+K}^C),\label{eq:G-target}\\
G_{t,K}^{C}
&=f_r^{Ta}(f_p^C(z_t^C),a_t)
 +\sum_{k=1}^{K-1}\gamma^k f_r^{Ta}(\hat z_{t+k}^C,a_{t+k})
 +\gamma^K V(\hat z_{t+K}^C;z_{t+K}^C).\label{eq:G-context}
\end{align}
The target and context estimates use the same reward head $f_r^{Ta}$.
For the first reward, the context estimate projects $z_t^C$ into target
coordinates using $f_p^C$. For later steps, it uses the states predicted
from $z_t^C$ and the recorded actions by Eq.~\eqref{eq:context-rollout},
without further observations.

The terminal value function $V$ evaluate the observed
target latent ($z^{Ta}$) for the \emph{environment} and \emph{target estimates}, and the predicted
context latent ($\hat{z}^C$) for the \emph{context estimate}. Since reward scales differ across control tasks, we normalise
the three return estimates per task to enable meaningful comparisons.
We use $\widetilde{G}^{\,\bullet}_{t,K}$ to denote the normalised
estimates where necessary for clarity.
Methods~\ref{app:certificate-evaluation} provides details
of the sampling and normalisation procedures.

\begin{figure}[htbp]
    \centering
    \includegraphics[width=\linewidth]{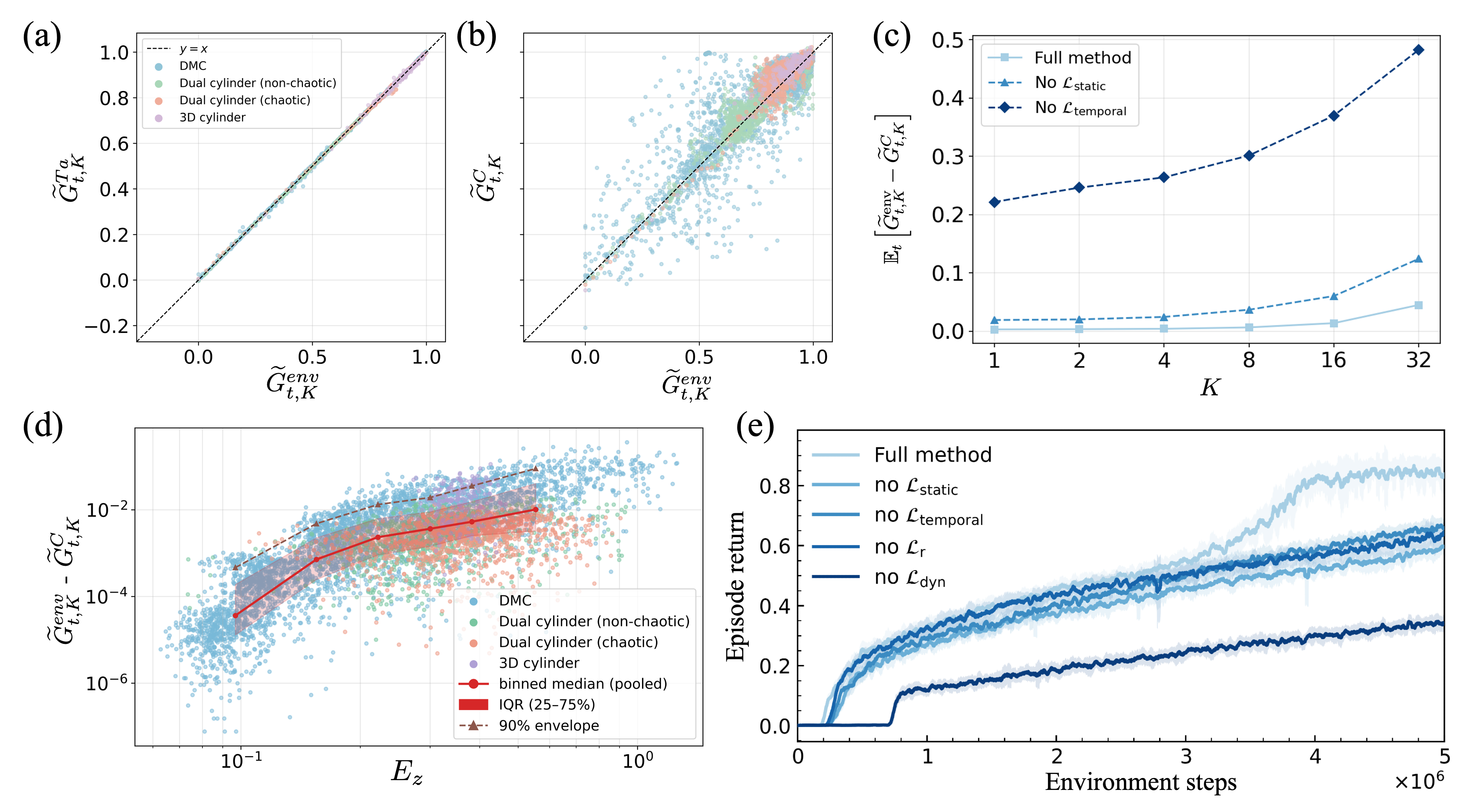}
    \caption{Return prediction and policy performance under sparse sensing.
    (a,b) Normalized \emph{target} and \emph{context estimates} against the \emph{environment estimate}
    for individual trajectory segments. Dashed lines denote equality.
    (c) Expected context return error versus horizon $K$ for the full method and variants trained without static or temporal alignment. The expectation $\mathbb E_t$ denotes an empirical average over sampled anchor times.
    (d) The normalized context return error against latent rollout discrepancy
    $E_z(t,K)$. The red line and shading show the pooled median and
    interquartile range within each bin. The dashed brown line shows the
    empirical 90\% envelope.
    (e) Episode return during training for the full method and variants
    omitting one representation-learning objective.}
    \label{fig:return certificate validation}
\end{figure}

In Figure~\ref{fig:return certificate validation}(a), the \emph{target estimates}, made from high-dimensional state information, lie close to the equality line. Since the target and environment estimates
share the same terminal value, this agreement shows that the reward head
closely reproduces the accumulated rewards when given the observed target
states. 
On the other hand, the \emph{context estimates} also track the \emph{environment estimates} but with greater scatter (panel~(b)). Thus while the context latent retains information about the rewards that follow the recorded actions, there is a clear loss of accuracy when future states must be inferred.

Figure~\ref{fig:return certificate validation}(c) examines how return-estimation accuracy varies with the prediction horizon. To assess the contributions of the two alignment objectives, we conduct ablation experiments in which the model is retrained from scratch with either the static or temporal alignment loss removed. Static alignment encourages the projected context embedding to match the current target embedding, whereas temporal alignment supervises the prediction of future target embeddings conditioned on recorded actions. We report the normalised discrepancy between the \emph{context} and \emph{environment estimates}. At $K=32$, this error is approximately $0.04$ for the full method, $0.12$ without static alignment, and $0.48$ without temporal alignment. Without temporal alignment, the error already reaches $0.22$ at $K=1$, indicating that temporal supervision improves return estimation even over short horizons, with increasingly pronounced benefits over longer sequences. These results suggest that errors in latent dynamics prediction may propagate into inaccuracies in estimating the reward consequences of actions. To investigate this relationship, we quantify the discounted discrepancy between the context-predicted embeddings and their corresponding target embeddings over each trajectory segment,
\begin{equation}\label{eq:certificate-latent-metric}
E_z(t,K)=\sum_{k=1}^{K}
\left\|\widehat z_{t+k}^{C}-z_{t+k}^{Ta}\right\|_2.
\end{equation}
Figure~\ref{fig:return certificate validation}(d) shows that segments with
larger $E_z(t,K)$ tend to have larger absolute errors in return estimation.

Finally, we examine how the same training objectives affect closed-loop
control. Figure~\ref{fig:return certificate validation}(e) shows that
removing target reward prediction, target dynamics prediction, static
alignment or temporal alignment lowers the final episode return
(Eqs.~\eqref{eq:temporal reward prediction loss},
\eqref{eq:target latent dynamics loss}, \eqref{eq:static} and
\eqref{eq:temporal}, respectively). Omitting target dynamics prediction produces the largest
drop. The two alignment ablations show a consistent pattern across both
evaluations. Without either form of alignment, the context latent yields less
accurate return estimates and the policy earns lower episode returns.

\section{Discussion}

Our results highlight two complementary principles for learning control
policies in sparsely observed spatio-temporal systems. First, effective
feedback control does not necessarily require reconstructing the full
physical state. By learning a compact, predictive representation from
privileged observations, PLatent concentrates learning on information
relevant to control, facilitating policy optimisation and providing a
structured target for distillation from sparse measurements. Second,
recovering this information from limited sensing requires both static
and temporal supervision. Static alignment encourages the context
encoder to recover the current target representation, while
action-conditioned temporal alignment encourages it to capture
how this representation evolves, making use of information distributed
across observation histories. Together, these design choices enable
PLatent to approach fully observed control performance across the
flow-control tasks and improve learning efficiency over strong
baselines across diverse control problems.

The physical analysis shows that context representations distinguish
stages of wake evolution and organise physically distinct flow
configurations using only sparse measurement histories, including
in chaotic systems. This organisation indicates that the learned
representations retain information relevant to the underlying dynamics
and subsequent control decisions. The return-estimation analysis
provides complementary evidence: larger latent prediction errors
are associated with larger return-estimation errors, while removing
representation-learning objectives degrades control performance.
Together, these findings support the importance of both learning
a control-relevant representation from privileged information and
transferring its predictive structure to the context encoder.

These benefits nevertheless depend on the informativeness of privileged
training observations and the control-relevant information recoverable
from sparse sensor histories. Distillation cannot resolve ambiguities
that persist under the available measurements, making sensor placement
and observation history length important design choices. Moreover,
the present evidence is limited to simulations; robustness to
measurement noise, changing operating conditions and sim-to-real
discrepancies remains to be established. Real-world experimental validation
will help determine when privileged simulation data can support
reliable feedback control with limited physical instrumentation.

\section{Methods}
\subsection{Dual-cylinder environment}\label{methods:dual_cylinder}

We consider two-dimensional direct numerical simulations (DNS)
of incompressible flow past two square cylinders at Reynolds
number $Re=100$. Both cylinders have side length $L=1$ and
centres $(x_b,y_b)=(0,(b-1)D)$, $b=1,2$, where $D=3$ and $D=2$
correspond to the non-chaotic and chaotic configurations,
respectively. The freestream velocity and fluid density are
$U_\infty=1$ and $\rho_\infty=1$. The environment extends the
single-cylinder configuration of~\cite{rabault2019artificial}
to two cylinders and solves the incompressible Navier--Stokes
equations using FEniCS and DOLFIN~\cite{logg2012automated},
with velocity field $\boldsymbol{v}_t$ and pressure field $p_t$.

Each cylinder has two blowing/suction jets on its upper and
lower surfaces near the trailing edge. The four jet regions
are defined by
\begin{equation}
\Gamma_i =
\left\{
\left(x,y_b+\frac{L}{2}(-1)^i\right):
x\in[L/2-w,L/2]
\right\},
\quad i=2b-1,2b,
\end{equation}
where $b=1,2$ and $w=0.1$ is the jet width.
The prescribed jet velocity is
\begin{equation}
\boldsymbol{U}^{(i)}_t(x)
=\frac{3Q^{(i)}_t}{2w}
\left[
1-\left(\frac{2x-L+w}{w}\right)^2
\right]\boldsymbol{n}^{(i)},
\quad i=1,\ldots,4,
\end{equation}
where $\boldsymbol{n}^{(i)}=(0,(-1)^i)$ is the outward
unit normal and $Q^{(i)}_t$ is the signed volumetric
flow rate per unit span. To enforce zero net mass flux
across all four jets, the raw control inputs
$\widehat{Q}^{(i)}_t$ are projected as
\begin{equation}\label{eq:Q4}
Q^{(i)}_t =
\widehat{Q}^{(i)}_t
-\frac{1}{4}\sum_{j=1}^{4}\widehat{Q}^{(j)}_t,
\quad i=1,\ldots,4,
\end{equation}
ensuring $\sum_{i=1}^{4}Q^{(i)}_t=0$.

Uniform velocity is prescribed at the inflow $\Gamma_I$
and lateral boundaries $\Gamma_D$, zero pressure at
the outflow $\Gamma_O$, and no-slip conditions on the
remaining cylinder walls $\Gamma_W$. The boundary
conditions are
\begin{equation}
\begin{aligned}
\boldsymbol{v}_t &= (U_\infty,0)
    &&\text{on }\Gamma_I\cup\Gamma_D,\\
\boldsymbol{v}_t &= \boldsymbol{0}
    &&\text{on }\Gamma_W,\\
p_t &= 0
    &&\text{on }\Gamma_O,\\
\boldsymbol{v}_t &= \boldsymbol{U}^{(i)}_t
    &&\text{on }\Gamma_i,\quad i=1,\ldots,4.
\end{aligned}
\end{equation}
The mesh is refined in the wake, near the cylinder
walls, and around the jets, with mesh-size ratios
of $0.45$, $0.075$, and $0.015$ relative to the
far-field mesh. The numerical time step is
$\Delta\tau=0.004$, and each control interval
$\Delta t=0.5$ comprises $125$ numerical steps.

\paragraph{Reward function.}
The total drag and lift forces, $F^D$ and $F^L$, are
obtained by integrating the surface traction over both
cylinders. Their coefficients are
\begin{equation}
C_d=\frac{F^D}{\rho_\infty U_\infty^2 L},
\qquad
C_l=\frac{F^L}{\rho_\infty U_\infty^2 L},
\end{equation}
normalised by the combined frontal length $2L$.
Following~\cite{xia2024active}, the control objective
is to maximise net power savings, with reward
\begin{equation}
\begin{aligned}
r_t &= \Delta P^D_t-P^{\mathrm{act}}_t,\\
\Delta P^D_t &=
\left(\overline{F}^{D,0}
-\langle F^D\rangle_t\right)U_\infty,\\
P^{\mathrm{act}}_t &=
\frac{\rho_\infty}{w^2}
\sum_{i=1}^{4}
\left|\langle Q^{(i)}\rangle_t\right|^3,
\end{aligned}
\end{equation}
where $\overline{F}^{D,0}$ is the time-averaged
uncontrolled drag over a sufficiently long baseline
interval, and $\langle\cdot\rangle_t$ denotes
averaging over $[t-\Delta t,t]$.
The actuation term estimates the power cost of
the four blowing/suction jets.

\paragraph{Sensors.}
Each cylinder is instrumented with $36$ surface
pressure sensors and $64$ wake pressure sensors.
Their locations are
\begin{equation}
\begin{aligned}
\mathcal{S}_b &=
\left\{
(x_b+z,y_b\pm L/2),\
(x_b\pm L/2,y_b+z):z\in Z
\right\},\\
\mathcal{W}_b &=
\left\{
(x_b+L/2+\xi,y_b+\eta):
\xi\in\Xi,\ \eta\in H
\right\},
\end{aligned}
\end{equation}
for $b=1,2$, with
\begin{equation}
\begin{aligned}
Z &= \{\pm0.1,\pm0.2,\pm0.3,\pm0.4,\pm0.5\},\\
\Xi &= \{0.25,0.5,1,1.5,2,3,4,5\},\\
H &= \{\pm0.25,\pm0.5,\pm1,\pm1.5\}.
\end{aligned}
\end{equation}
Thus, $|\mathcal{S}_b|=36$ and
$|\mathcal{W}_b|=64$, with the two cylinders
providing $200$ pressure measurement channels
in total.

The privileged target encoder receives all pressure
measurements and the four control inputs, whereas
the context encoder uses only four pressure sensors,
located near the upper and lower corners of the
trailing face of each cylinder:
\begin{equation}
\mathcal{S}^{C}=
\left\{
(L/2,y_b\pm0.4):b=1,2
\right\}.
\end{equation}
Denoting the four raw control inputs by
$\widehat{\boldsymbol{Q}}_t$, the corresponding
observations are
\begin{equation}
\begin{aligned}
\boldsymbol{o}^{Ta}_t
&=\left[
\bigl(p_t(\boldsymbol{s})\bigr)_{
\boldsymbol{s}\in\mathcal{S}_1\cup\mathcal{W}_1},
\bigl(p_t(\boldsymbol{s})\bigr)_{
\boldsymbol{s}\in\mathcal{S}_2\cup\mathcal{W}_2},
\widehat{\boldsymbol{Q}}_t
\right]\in\mathbb{R}^{204},\\
\boldsymbol{o}^{C}_t
&=\left[
\bigl(p_t(\boldsymbol{s})\bigr)_{
\boldsymbol{s}\in\mathcal{S}^{C}},
\widehat{\boldsymbol{Q}}_t
\right]\in\mathbb{R}^{8}.
\end{aligned}
\end{equation}
Here, the brackets denote concatenation in a fixed
order. The context encoder processes a history of
$60$ consecutive control steps, while the target
encoder uses the full instantaneous observation.

\subsection{Three-dimensional cylinder environment}
\label{methods:cylinder_3d}

We consider three-dimensional simulations of incompressible
flow past a circular cylinder using the medium-difficulty
\texttt{CylinderJet3D-medium-v0} environment in
FluidGym~\cite{becktepe2026plug}. The cylinder has diameter
$d=1$ and span $L_z=4$, and is placed in a channel of dimensions
$22\times4.1\times4$ in the streamwise, cross-stream, and
spanwise directions, respectively. Its axis is located
$2d$ downstream of the inlet and $0.05d$ below the channel
centreline. The mean inlet velocity and fluid density are
$\overline{U}=1$ and $\rho_\infty=1$, giving Reynolds number
$Re=\overline{U}d/\nu=250$.
The incompressible Navier--Stokes equations are solved using
FluidGym's GPU-accelerated PICT solver, with a collocated
finite-volume discretisation and the pressure-implicit
with splitting of operators (PISO) algorithm. Time integration
uses the implicit Euler scheme.

A parabolic velocity profile is prescribed at the inlet,
with no-slip conditions on the channel walls and the cylinder
surface outside the jets. An advective condition is imposed
at the outlet, and periodic conditions are applied in the
spanwise direction. The body-fitted multiblock mesh has
$128$ cells around the cylinder circumference and $32$ cells
along the span. The nominal numerical time step is
$\Delta\tau=0.01$, with adaptive internal substeps satisfying
a target CFL number of $0.8$. Each control interval has
duration $\Delta t=0.25$.

Eight independently controlled pairs of blowing/suction jets
are distributed along the cylinder span. Each pair occupies
a spanwise segment of length $L_z/8=0.5$ and acts on the
upper and lower cylinder surfaces. The jets have matched
parabolic profiles, with opposite signed volumetric flow
rates satisfying
\begin{equation}
Q^{(j,+)}_t+Q^{(j,-)}_t=0,
\qquad j=1,\ldots,8.
\end{equation}
The eight normalised control inputs are
$\boldsymbol{a}_t\in[-1,1]^8$, with jet velocities scaled by
$\overline{U}$. To smooth the actuation, the applied control
at numerical step $n$ is updated according to
\begin{equation}
\boldsymbol{c}_{n+1}
=\boldsymbol{c}_n
+\alpha\left(\boldsymbol{a}_t-\boldsymbol{c}_n\right),
\qquad \alpha=0.1,
\end{equation}
where $\boldsymbol{a}_t$ is held fixed over the control
interval.

\paragraph{Reward function.}
The total drag and lift forces, $F^D$ and $F^L$, are obtained
by integrating the surface traction over the cylinder.
Their coefficients are
\begin{equation}
C_d=\frac{F^D}{\tfrac12\rho_\infty\overline{U}^{2}dL_z},
\qquad
C_l=\frac{F^L}{\tfrac12\rho_\infty\overline{U}^{2}dL_z},
\end{equation}
normalised by the frontal area $dL_z$. We retain the
FluidGym objective of reducing drag while penalising
mean lift, with reward
\begin{equation}
r_t=\overline{C}^{\,0}_d
-\langle C_d\rangle_t
-\left|\langle C_l\rangle_t\right|,
\end{equation}
where $\overline{C}^{\,0}_d$ is the time-averaged uncontrolled
drag coefficient and $\langle\cdot\rangle_t$ denotes
averaging over $[t-\Delta t,t]$.

\paragraph{Sensors.}
We retain FluidGym's sensor layout and use pressure
measurements as observations. The layout contains $151$
measurement channels in each of $16$ spanwise planes.
Each plane contains two rings with $36$ angular samples
each, at nominal radii $0.625d$ and $d$ from the cylinder
axis, together with $79$ additional channels around the
cylinder and in the wake. The privileged target encoder
receives all $2416$ pressure measurements. The context
encoder receives only the uppermost probe on the innermost
ring in each plane, giving $16$ pressure measurements
distributed along the span.

Let $\boldsymbol{s}_{i,k}$ denote the location of measurement
channel $i$ in spanwise plane $k$, and let $i_\star$ identify
the selected uppermost inner-ring probe. The corresponding
observations are
\begin{equation}
\begin{aligned}
\boldsymbol{o}^{Ta}_t
&=\left[
p_t(\boldsymbol{s}_{i,k})
\right]_{\substack{i=1,\ldots,151\\k=1,\ldots,16}}
\in\mathbb{R}^{2416},\\
\boldsymbol{o}^{C}_t
&=\left[
p_t(\boldsymbol{s}_{i_\star,k})
\right]_{k=1}^{16}
\in\mathbb{R}^{16}.
\end{aligned}
\end{equation}
The brackets denote concatenation in a fixed order.
The target encoder uses the instantaneous privileged
observation, whereas the context encoder processes a
history of the sparse pressure measurements.

\subsection{Training objectives and implementation details}
\label{app:training}
The target predictor and reward head are fitted on replayed sequences of
length $K$. With $d(x,y)=\|x-y\|_2$ and $\operatorname{sg}$ denoting a
stop-gradient target, their objectives are
\begin{align}
\hat z_t^{Ta}&=z_t^{Ta}, &
\hat z_{t+k}^{Ta}&=f_z^{Ta}(\hat z_{t+k-1}^{Ta},a_{t+k-1}),
\quad k=1,\ldots,K,\label{eq:targetlatent rollout}\\
\mathcal L_{\mathrm{dyn}}^{Ta}
&=\sum_{k=1}^K d^2(\hat z_{t+k}^{Ta},\operatorname{sg}(z_{t+k}^{Ta})),
\label{eq:target latent dynamics loss}\\
\mathcal L_r^{Ta}
&=\sum_{k=0}^{K-1}\big(f_r^{Ta}(\hat z_{t+k}^{Ta},a_{t+k})-r_{t+k}\big)^2.
\label{eq:temporal reward prediction loss}
\end{align}
The target representation also enters the critic. In the soft actor--critic
objective, a target for $Q_{\phi_i}(z_t^{Ta},a_t)$ is
\begin{equation}
y_t=r_t+\gamma\mathbb E_{a'\sim\pi_\theta(\cdot\mid z_{t+1}^C)}
\left[\min_j Q_{\bar\phi_j}(\bar z_{t+1}^{Ta},a')
-\alpha\log\pi_\theta(a'\mid z_{t+1}^C)\right],
\end{equation}
where $\bar z_{t+1}^{Ta}$ comes from the target copy of the encoder.
The target encoder, critic, dynamics model and reward head are trained
with their corresponding terms in
\begin{equation}\label{eq:target-objective}
\mathcal L^{Ta}
=\mathcal L_Q
+\lambda_{\mathrm{dyn}}^{Ta}\mathcal L_{\mathrm{dyn}}^{Ta}
+\lambda_r^{Ta}\mathcal L_r^{Ta},
\end{equation}
where $\mathcal L_Q$ is the sum of the critics' squared Bellman residuals
using the detached target $y_t$. The weights set the relative strengths
of the auxiliary losses. The stop-gradient targets in the dynamics loss
block its target-side gradient, while its rollout remains differentiable
through the initial latent $z_t^{Ta}$.
The context objective is
\begin{equation}\label{eq:context-objective}
\mathcal L^C=\lambda_{\mathrm{stat}}^C\mathcal L_{\mathrm{static}}
 +\lambda_{\mathrm{temp}}^C\mathcal L_{\mathrm{temporal}}.
\end{equation}
The target embeddings in these two terms are stop-gradient targets, so
context distillation does not update the target branch. This does not
freeze the target encoder, which is updated by $\mathcal L^{Ta}$.
The asymmetric SAC actor objective is
\begin{equation}\label{eq:actor-objective}
\mathcal L_\pi
=\mathbb E_{h_t,o^{Ta}\sim\mathcal D,\,a\sim\pi_\theta(\cdot\mid z_t^C)}
\left[\alpha\log\pi_\theta(a\mid z_t^C)
-\min_j Q_{\phi_j}(z_t^{Ta},a)\right],
\end{equation}
where $\mathcal D$ is the replay buffer. The actor receives $z_t^C$, while
its sampled action is evaluated by critics conditioned on $z_t^{Ta}$.
The static head and both dynamics models provide training signals and are
not required for deployed action selection.

\subsection{Return-estimation evaluation}
\label{app:certificate-evaluation}

For each anchor time $t$ and horizon $K$, the evaluation in
Section~\ref{sec:return certificate validation} uses the three estimates
in Eqs.~\eqref{eq:G-environment}--\eqref{eq:G-context} along a trajectory generated by the
trained deterministic context policy. All comparisons use the same recorded
action sequence. The terminal soft value is estimated by Monte Carlo sampling:
\begin{equation}\label{eq:certificate-mc-value}
V(z;x)
\approx
\frac{1}{M}
\sum_{m=1}^{M}
\left[
\min_{j\in\{1,2\}}Q_{\bar\phi_j}(z,a_m)
-\alpha\log\pi_\theta(a_m\mid x)
\right],
\end{equation}
Here $M=64$ and $a_m\sim\pi_\theta(\cdot\mid x)$, with
$x=z^C_{t+K}$ fixed to the realised terminal context. The same action samples
are reused for all terminal critic inputs. This removes differences due
solely to using independent sample sets; the value estimate itself remains
a Monte Carlo approximation. The deterministic policy generates the recorded
trajectory, whereas the terminal soft value averages over the stochastic
actor, as required by Equation~\eqref{eq:certificate-mc-value}.

\paragraph{Per-task normalisation.}
For Figure~\ref{fig:return certificate validation}(a,b,d),
we normalise the three return estimates per task before pooling
results across tasks with different reward scales.
For task $\tau$, let $\mathcal{T}_\tau$ denote the set of anchor
times across all evaluation episodes. We define the normalisation
statistics using only the environment estimates:
\begin{equation}\label{eq:certificate-task-norm-stats}
m_\tau = \min_{t\in\mathcal{T}_\tau} G^{\mathrm{env}}_{t,K},
\qquad
s_\tau =
\begin{cases}
\max_{t\in\mathcal{T}_\tau} G^{\mathrm{env}}_{t,K} - m_\tau,
& \text{if the range is } \ge \delta,\\
1, & \text{otherwise},
\end{cases}
\end{equation}
where $\delta=10^{-8}$ prevents division by zero.
The same transformation is applied to all three estimates:
\begin{equation}\label{eq:certificate-task-norm}
\widetilde{G}^{\,\bullet}_{t,K}
=
\frac{G^{\,\bullet}_{t,K}-m_\tau}{s_\tau},
\qquad
\bullet\in\{\mathrm{env},\,\mathrm{Ta},\,C\}.
\end{equation}
This maps the environment estimates to $[0,1]$, while the
target and context estimates may fall outside this range.
Using a common transformation preserves the identity line,
scales estimation errors by $1/s_\tau$, and leaves
within-task Pearson correlations unchanged.

\subsection{Training parameters}
\label{methods:training_parameter}

The network architectures and training hyperparameters for PLatent,
RNN-SAC and Informed Dreamer are summarised in
Tables~\ref{tab:hyperparams}, \ref{tab:rnn_sac_hyperparams}
and \ref{tab:informed_dreamer_hyperparams}, respectively.
For PLatent, we use a common configuration across environments,
with input and output dimensions adapted to each task.
The four target- and context-side prediction and projection heads
are independently parameterised MLPs described in Table~\ref{tab:hyperparams}.

\begin{table}[ht]
\centering
\caption{Training hyperparameters for RNN-SAC.}
\label{tab:rnn_sac_hyperparams}
\begin{tabular}{ll}
\hline
\textbf{Parameter} & \textbf{Value} \\
\hline
\multicolumn{2}{l}{\textit{Recurrent architecture}} \\
Sequence model & GRU \\
RNN hidden size & 128 \\
Observation / action / reward embedding & 32 / 16 / 16 \\
Actor \& critic MLP layers & $512 \times 2$ \\
\hline
\multicolumn{2}{l}{\textit{SAC}} \\
Learning rate & $1 \times 10^{-4}$ \\
Discount factor $\gamma$ & 0.99 \\
Soft target update $\tau$ & 0.005 \\
Entropy coefficient $\alpha$ & auto-tuned (init 0.2) \\
\hline
\multicolumn{2}{l}{\textit{Training}} \\
Initial random rollouts & 10 \\
Rollouts per iteration & 1 \\
Replay buffer size & $1 \times 10^{6}$ \\
Batch size (sequences) & 64 \\
Sampled sequence length & 64 \\
Updates per iteration & 1.0 \\
\hline
\end{tabular}
\end{table}

\begin{table}[ht]
\centering
\caption{Training hyperparameters for Informed Dreamer (DreamerV3).}
\label{tab:informed_dreamer_hyperparams}
\begin{tabular}{ll}
\hline
\textbf{Parameter} & \textbf{Value} \\
\hline
\multicolumn{2}{l}{\textit{World model (RSSM, small)}} \\
Deterministic state size & 512 \\
Stochastic state & $32 \times 32$ discrete \\
MLP units / layers & $512 \times 2$ \\
World-model learning rate & $1 \times 10^{-4}$ \\
Encoder input & observed subset (masked obs) \\
Decoder target & full state \\
\hline
\multicolumn{2}{l}{\textit{Actor--critic (imagination)}} \\
Actor / critic learning rate & $10^{-4}$ \\
Imagination horizon & 15 \\
Return $\lambda$ & 0.95 \\
Discount horizon & 333 ($\gamma \approx 0.997$) \\
Entropy scale & $3 \times 10^{-4}$ \\
\hline
\multicolumn{2}{l}{\textit{Training}} \\
Batch size $\times$ sequence length & $16 \times 64$ \\
Replay buffer size & $1 \times 10^{6}$ \\
Train ratio (replayed / env steps) & 32 \\
\hline
\end{tabular}
\end{table}

\begin{table}[ht]
\centering
\caption{Hyper-parameters of PLatent framework.}
\label{tab:hyperparams}
\begin{tabular}{lc}
\toprule
\textbf{Parameter} & \textbf{Value} \\
\midrule
Optimizer / learning rate & Adam, $10^{-4}$ \\
Discount $\gamma$ & 0.99 \\
Target smoothing $\tau$ & 0.005 \\
Entropy coefficient $\alpha$ & auto (init 0.1) \\
Batch size & 1024 \\
Replay buffer size & $5\times10^{6}$ \\
Actor / critic MLP & $512 \times 2$ \\
\midrule
Latent dimension $L$ & 52 \\
Encoder hidden dimension $H$ & 512 \\
Multistep horizon $K$ & 3 \\
Temporal coefficient $\rho$ & 0.5 \\
Representation learning rate & $10^{-4}$ \\
Student gradient steps / update & 10 \\
\midrule
Teacher dynamics head & $(L{+}|\mathcal{A}|) \to 512 \to L$, 2 layers \\
Teacher reward head & $(L{+}|\mathcal{A}|) \to 512 \to 1$, 2 layers \\
Student static head & $L \to L \to L$, 2 layers \\
Student temporal head & $(L{+}|\mathcal{A}|) \to 512 \to L$, 2 layers \\
\bottomrule
\end{tabular}
\end{table}

\subsection{DMC observation setup}
\label{app:observation setup}

Table~\ref{tab:dmc_observation} summarises the full observations and the subsets available to the context encoder in the DMC environments.

\begin{table}[H]
\centering
\caption{
Partially observable DeepMind Control Suite (DMC) benchmark.
For each domain, we report the components of the full flattened observation
and the subset retained by the deployable policy.
All tasks within the same domain use the same sensor selection.
The reported sparse dimension refers only to the retained physical
measurements at a single time step; the policy input additionally includes
the previous action and a history of the preceding $30$ steps.
}
\label{tab:pobs-dmc}
\label{tab:dmc_observation}

\small
\setlength{\tabcolsep}{3.5pt}
\renewcommand{\arraystretch}{1.18}

\begin{tabularx}{\textwidth}{
    @{}
    l
    l
    >{\centering\arraybackslash}p{0.8cm}
    X
    >{\centering\arraybackslash}p{1.1cm}
    X
    @{}
}
\toprule
Domain &
Tasks &
\makecell{Full\\dim.} &
\makecell[l]{Full observation\\components} &
\makecell{Sparse\\dim.} &
\makecell[l]{Retained deployable\\sensors}
\\
\midrule

Walker &
walk, run, stand &
24 &
orientations $[0\text{--}13]$;
height $[14]$;
joint and root velocities $[15\text{--}23]$
&
1 &
torso pitch relative to gravity $[1]$
\\
\addlinespace

Hopper &
hop, stand &
15 &
positions $[0\text{--}5]$;
velocities $[6\text{--}12]$;
touch sensors $[13\text{--}14]$
&
1 &
torso pitch relative to gravity $[1]$
\\
\addlinespace

Cheetah &
run &
17 &
positions $[0\text{--}7]$;
velocities $[8\text{--}16]$
&
1 &
torso pitch relative to gravity $[1]$
\\
\addlinespace

Humanoid &
stand, walk, run &
67 &
joint angles $[0\text{--}20]$;
head height $[21]$;
extremity positions $[22\text{--}33]$;
torso vertical projection $[34\text{--}36]$;
centre-of-mass velocity $[37\text{--}39]$;
joint and root velocities $[40\text{--}66]$
&
8 &
egocentric left- and right-foot heights $[27,\,33]$;
torso vertical projection $[34\text{--}36]$;
centre-of-mass velocity $[37\text{--}39]$
\\
\addlinespace

Quadruped &
walk, run &
78 &
egocentric joint state $[0\text{--}43]$;
torso velocity $[44\text{--}46]$;
torso uprightness $[47]$;
IMU $[48\text{--}53]$;
toe force--torque measurements $[54\text{--}77]$
&
8 &
torso linear velocity in the body frame $[44\text{--}46]$;
torso uprightness $[47]$;
normal contact-force measurements at the four toes
$[56,\,62,\,68,\,74]$
\\
\addlinespace

Swimmer15 &
swimmer15 &
61 &
joint angles $[0\text{--}13]$;
nose-to-target vector $[14\text{--}15]$;
per-link body velocities $[16\text{--}60]$
&
7 &
first and last joint angles $[0,\,13]$;
nose-to-target vector $[14,\,15]$;
head-link velocity $[16]$;
tail-link velocity components $[59,\,60]$
\\

\bottomrule
\end{tabularx}
\end{table}

\subsection{Partially observable DMC benchmark}
\label{sec:DMC}
We evaluate PLatent on 12 partially observable tasks across six domains of the DeepMind Control Suite (DMC). Rather than arbitrarily masking observation dimensions, we retain a small set of physically interpretable measurements while withholding most joint-space information. In the planar domains (\texttt{walker}, \texttt{hopper}, and \texttt{cheetah}), the policy observes only the torso pitch relative to gravity. For \texttt{humanoid}, the retained measurements comprise foot heights, torso vertical orientation, and centre-of-mass velocity; for \texttt{quadruped}, they include torso velocity, uprightness, and normal contact forces at the four toes. In \texttt{swimmer15}, the policy receives two joint angles, the nose-to-target vector, and selected head- and tail-link velocities. These selections reduce the instantaneous observation to 1--8 dimensions, leaving much of the articulated state unobserved. The policy additionally uses the previous action and a history of the preceding 30 steps to infer control-relevant information from temporal context. The complete observation specifications are provided in Methods~\ref{app:observation setup}.

\begin{figure}[htbp]
    \centering
    \includegraphics[width=\linewidth]{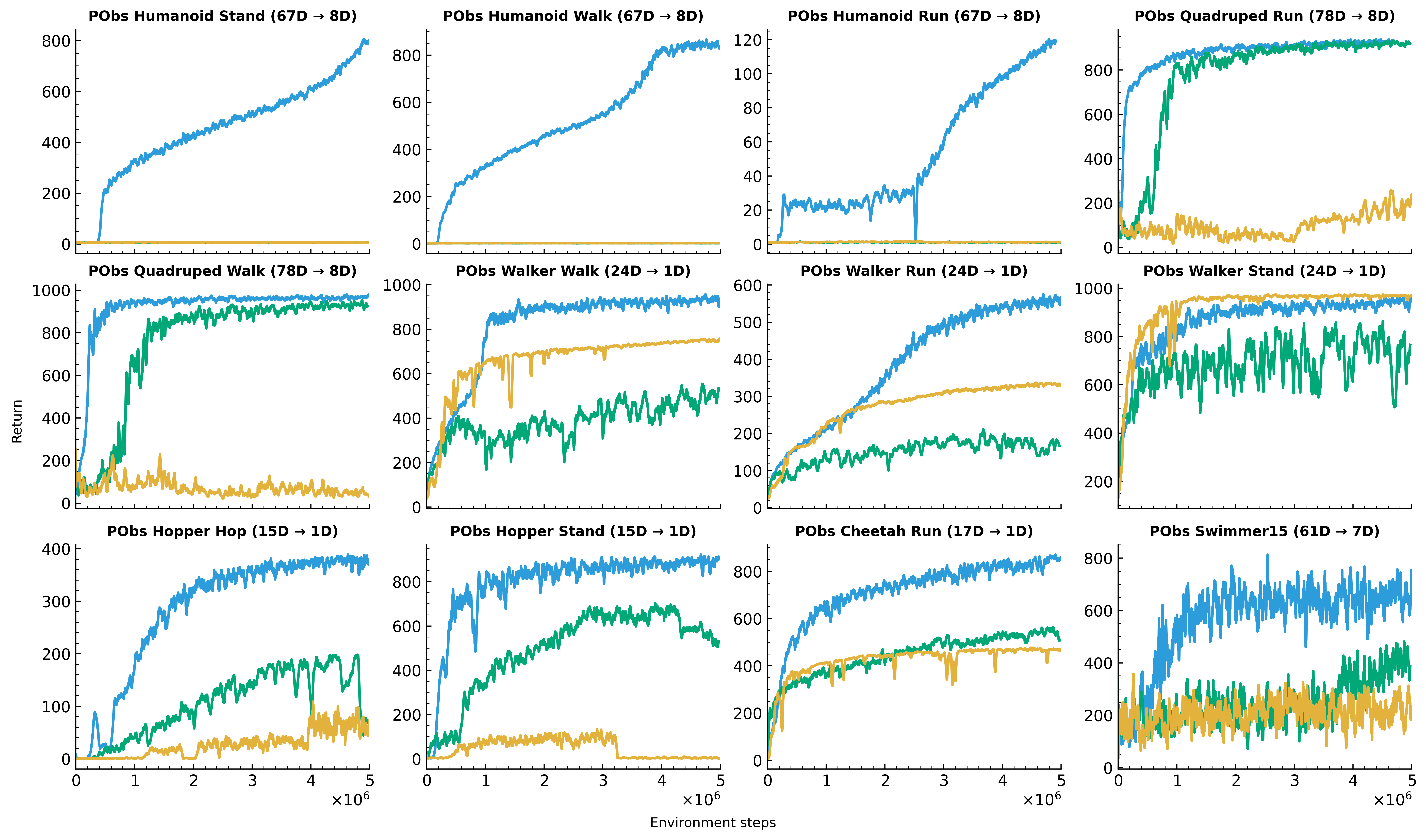}
    \caption{Episode return during training on the 12 partially observed DMC tasks. Blue, green and orange curves correspond to PLatent, Informed Dreamer and RNN-SAC, respectively.}
    \label{fig:DMC control suit.}
\end{figure}

Figure~\ref{fig:DMC control suit.} shows that PLatent improves control performance across diverse partially observable locomotion and swimming tasks. The gains are particularly pronounced in \texttt{humanoid} and several \texttt{walker} tasks, where the retained measurements provide limited instantaneous information about hidden joint configurations and motion. These results suggest that learning predictive representations from privileged information during training can improve control under sparse sensing, extending the applicability of PLatent beyond fluid dynamics.

\section*{Data availability}
All data used in this study were generated through numerical simulations. The numerical data supporting the findings of this study will be made publicly available in a repository upon publication.

\newpage
\bibliographystyle{unsrtnat}
\bibliography{sample}

\section*{Acknowledgements}
J.P. acknowledges support from UKRI Frontier Guarantee Grant EP/Y004094/1 and from a UKRI Turing AI Pioneer Interdisciplinary Fellowship. We also acknowledge support from the Edinburgh International Data Facility (EIDF) and the Data-Driven Innovation Programme at the University of Edinburgh. J.Z. acknowledges support from the President's Scholarship at Imperial College London. 

\section*{Author contributions}
J.Z., J.P. and G.R. conceptualised the study and developed the methodology. J.Z. implemented the algorithms, conducted the numerical experiments, analysed the results and wrote the original draft. J.P. and G.R. secured funding. All authors contributed to the writing and revision of the manuscript.

\section*{Competing interests}
J.P. is employed part-time by Google. His contributions
to this research were made entirely at the University
of Edinburgh. The remaining authors declare no
competing interests.

\end{document}